\documentclass[aps,prd,superscriptaddress,nofootinbib,twocolumn,notitlepage,longbibliography,10pt]{revtex4-2}

\usepackage{amsmath,amssymb,amsbsy,amstext,amsfonts,mathrsfs,latexsym,bm,physics,graphicx,mathtools,float}
\usepackage{xcolor}
\usepackage[colorlinks=true,urlcolor=blue,anchorcolor=blue,citecolor=blue,linkcolor=blue,linktocpage=true,pdfa=true]{hyperref}

\newcommand{\ba}{\begin{aligned}}
\newcommand{\ea}{\end{aligned}}

\newcommand{\mcs}{\mathcal{S}}

\begin{document}
\raggedbottom

\title{No Critical Points for Static Charged BTZ Black Holes Sourced by Nonlinear Electrodynamics}

\author{Brayden R. Hull}
\email{brayden.hull@uleth.ca}
\affiliation{Department of Physics \& Astronomy and Quantum Horizons Alberta, University of Lethbridge, Lethbridge, AB, Canada}

\begin{abstract}
    It is well known that the static Maxwell-charged BTZ black hole does not admit critical behaviour, such as a van der Waals-style transition. We examine the possibility of critical behaviour for BTZ-like black holes which are sourced by nonlinear electrodynamics with a radial electric field. We show that no critical behaviour, and hence no phase transition in the canonical ensemble, is possible for these types of black holes under the assumptions of a point-like charge distribution, along with a charge sector not depending on the AdS length $\ell$. These results differ from those for 3+1-dimensional charged black holes which possess van der Waals-style critical points and phase behaviour. 
\end{abstract}
\maketitle

\section{Introduction}

Gravity in three dimensions is much simpler than in four dimensions, on both physical and mathematical grounds\footnote{The regime of three-dimensional general relativity, which was first considered in~\cite{Staruszkiewicz:1963zza} for point particles, has undergone extensive study~\cite{Deser:1983nh,Deser:1983tn,Witten:1988hc,Witten:2007kt,Carlip:2005zn,Deser:1988qn,tHooft:1988qqn,Witten:1989sx}.}. Firstly, the Weyl tensor is identically zero in three dimensions; thus the Riemann tensor can be entirely characterized via the Ricci tensor. This characteristic implies that all vacuum solutions, with $\Lambda=0$, of the Einstein field equations are \textit{locally flat}, while those with $\Lambda \ne 0$ are locally (A)dS. Additionally, there are no propagating degrees of freedom in three dimensions due to this feature~\cite{Gott:1982qg}. Another simplification is that the loss of one spacetime coordinate gives rise to differential equations that are generally more amenable to yielding closed-form solutions~\cite{Garcia-Diaz:2017cpv}. The most famous solution is the Ba\ nados--Teitelboim--Zanelli (BTZ) black hole~\cite{BTZ,BTZ2}, which describes an uncharged rotating black hole with a negative cosmological constant. In addition to the rotating solution described in~\cite{BTZ}, the authors also constructed the static charged solution, wherein they coupled gravity to Maxwell electrodynamics.

Like general relativity for gravitation, Maxwell electrodynamics is a well-supported classical theory of electromagnetism. However, this success has not stopped the study of alternative theories of electrodynamics. Born--Infeld electrodynamics~\cite{BornInfeld} is considered the cornerstone of nonlinear electrodynamics (NLED), and was introduced as a means to regularize the divergence of a point particle's electric field predicted by Maxwell electrodynamics. Since then, the field of nonlinear electrodynamics has grown substantially. The coupling of gravitation to nonlinear electrodynamics was introduced in the early 1960s~\cite{Asher} and remains an active field of research. BTZ black holes coupled to nonlinear electrodynamics have been extensively discussed in~\cite{Breton_1,Garcia,Canate,Yamazaki:2001ue,HabibMazharimousavi:2013duq,Tataryn:2019aud,Canate:2018chw,PhysRevD.104.064006,Cataldo:2000ns} for both static and stationary spacetimes. These studies focused on the classical solutions and their spacetime structure, with little or no attention to thermodynamic behaviour.

The earliest studies on phase behaviour of BTZ black holes were in non-extended phase space, wherein the cosmological constant was not interpreted as thermodynamic pressure. The uncharged black hole solution exhibits the Hawking--Page transition~\cite{Hawking:1982dh} between the black hole phase and thermal AdS~\cite{Zaslavsky:1994dx,Myung:2006sq,Eune:2013qs,Cai:1996df}. For charged black holes at fixed charge, however, this transition is forbidden by charge conservation, since thermal AdS is uncharged. Moreover, under extended phase-space thermodynamics with the cosmological constant acting as thermodynamic pressure~\cite{Kastor:2009wy}, there are no critical points for the charged BTZ black hole, hence no phase transitions in the canonical ensemble~\cite{Frassino:2015oca,Dhumuntarao:2021lch,Gunasekaran:2012dq}. For nonlinear electrodynamics, studies have been conducted for BTZ-like black holes~\cite{Paul:2023qvh,Cataldo:2020cxm,Myung:2008kd,Dehghani:2020yrb}, which have also shown for the cases studied that no phase behaviour is possible.

More recent work~\cite{Gaete:2020gdt}, however, has claimed that there \textit{are} critical points and phase behaviour for the charged BTZ black hole, and the behaviour mimics that of a van der Waals gas. This work~\cite{Gaete:2020gdt} uses Maxwell electrodynamics, but it uses a non-vacuum charge density profile that is Gaussian in nature, and therefore lies outside the point-like charge distribution we consider here. As a result, the black hole solution is now dependent on gamma functions. Additionally, the mass parameter is fixed to unity, such that the origin of the spacetime is locally flat and no longer contains any conical singularities. For the regime of nonlinear electrodynamics, one study~\cite{Wang_2020} claimed to have shown that there is critical behaviour of charged black holes in 2+1 dimensions due to NLED effects. However, we disagree with the results of~\cite{Wang_2020}, since they do not provide a specific Lagrangian written in terms of any electromagnetic invariants.

In this work we show that, for a point-like charge distribution, no critical behaviour can be present for radially charged static black holes sourced by an arbitrary NLED theory that is independent of the AdS length. In Sec. II we present the gravitational and electromagnetic field equations with a brief review of nonlinear electrodynamics. In Sec. III we discuss static black holes with a radial electric field, and classify the generalized form of their solutions. In Sec. IV we discuss the thermodynamics of our black holes and demonstrate that no criticality can be present for these black holes. We close in Sec. V with a brief conclusion.

\section{Nonlinear Electrodynamics and Field Equations}
\subsection{Gravitational Field Equations}

We begin with the following action
\begin{equation} \label{Action1}
S_{G} = \int d^3 x \sqrt{-g} \left[ \frac{1}{16 \pi }( R - 2 \Lambda) + \mathcal{L}(\psi,g_{\mu \nu}) \right],
\end{equation}
where we have set $G_3=1$ for simplicity, 
and the variation with respect to the metric yields the gravitational field equations
\begin{equation} \label{eq:FieldEq}
    R_{\mu \nu} - \frac{1}{2}g_{\mu \nu} R + \Lambda g_{\mu \nu} = 8 \pi   T_{\mu \nu}
\end{equation}
 with  $T_{\mu \nu}$   the stress-energy tensor associated with the additional matter fields encoded in $\mathcal{L}$, which we define through
\begin{equation}
\begin{aligned}
T_{\mu \nu} & = \frac{-2}{\sqrt{-g}} \frac{\delta\left(\sqrt{-g} \mathcal{L}(\psi,g_{\mu \nu})\right)}{\delta g^{\mu \nu}} \\
& = - 2 \frac{\partial \mathcal{L}(\psi,g_{\mu \nu})}{\partial g^{\mu \nu}} + \mathcal{L}(\psi,g_{\mu \nu}) g_{\mu \nu}.
\end{aligned}
\end{equation}

\subsection{Nonlinear Electrodynamics}

Our matter source in \eqref{Action1} will be given by nonlinear electrodynamics, thus $\mathcal{L}(\psi,g_{\mu \nu}) \equiv \mathcal{L}_{\rm NLED}$. As such, we briefly review nonlinear electrodynamics here. To formulate our nonlinear electrodynamic theory, we use a 3-potential of the form
\begin{equation}
\mathrm{A} = A_{\mu} \dd x^\mu
\end{equation}
where we will define $A_\mu =(- \phi, A_i)$ to match Minkowski spacetime conventions with a signature of the form $[-,+,+]$. From the 3-potential, we construct our field strength via the standard exterior derivative, $\mathrm{F} = \dd \mathrm{A}$; in index notation
\begin{equation}
\mathrm{F}=\frac{1}{2} F_{\mu \nu} \dd x^\mu \wedge \dd x^\nu, \quad F_{\mu \nu}=\partial_\mu A_\nu-\partial_\nu A_\mu.
\end{equation}
The only electromagnetic invariant available in three dimensions built \textit{purely} from the field-strength tensor is $\mathcal{S}=\frac{1}{4}F_{\mu \nu} F^{\mu \nu}$. Consequently, our NLED Lagrangian density is given by
\begin{equation}
\mathcal{L}_{\rm NLED}=- L(\mathcal{S})
\end{equation}
where $L(\mcs)$ is an arbitrary function of the invariant $\mcs$; for Maxwell electrodynamics, we define $L(\mcs)=  \mcs$. The generalized source-free Maxwell equations will now read
\begin{equation} \label{eq:gen_max}
    \begin{aligned}
    & \partial_{[\alpha}F_{\beta \gamma]}=0 \\
    & \nabla_\mu\left(L_{\mathcal{S}} F^{\mu \nu}\right) \equiv \frac{1}{\sqrt{-g}} \partial_\mu(\sqrt{-g}L_\mathcal{S}F^{\mu\nu})=0
    \end{aligned}
\end{equation}
where $L_\mcs = \partial L(\mcs)/\partial \mcs $. The first equation is unchanged from Maxwell electrodynamics as it simply represents the Bianchi identity, whereas the second equation picks up the details of the NLED portion. With this form of our NLED Lagrangian we may easily write down the corresponding stress-energy tensor
\begin{equation} \label{SE-tensor}
    T_{\mu \nu} =L_\mathcal{S}F_{\mu\alpha}F_\nu{}^\alpha - L(\mcs) g_{\mu\nu}.
\end{equation}
The equations of motion given by \eqref{eq:FieldEq}, \eqref{eq:gen_max} in conjunction with \eqref{SE-tensor} provide the complete set of equations necessary to solve  nonlinear electrodynamics coupled to gravity. The only remaining assumptions needed are on the form of the spacetime in question, along with the 3-potential and $L(\mcs)$, which are outlined in the next section.

\section{Static Black Holes}

Our focus is on black hole solutions coupled with NLED, in particular static black holes with a line element of the form
\begin{equation} \label{eq:sss}
    d s^2=-f(r) d t^2+\frac{d r^2}{g(r)}+r^2 d \varphi^2
\end{equation}
which contains two metric functions $f(r),g(r)$. Our coordinates are identified by $-\infty<t<\infty, 0<r<\infty \text { and } 0 \leq \varphi \leq 2 \pi$. For the 3-potential, the most general form which adheres to static fields supported by our spacetime is given by
\begin{equation}
    \mathrm{A}=- \phi(r) \mathrm{d} t+H(r) \mathrm{d} \varphi+c t \mathrm{ d} \varphi,
\end{equation}
up to gauge transformations \footnote{A term of the form $a t \mathrm{d} r$ with $a$ being a constant can be absorbed into $\phi(r)$. }. This 3-potential supports two electric field components, radial and azimuthal, and one magnetic field component. We are interested solely in electric field solutions which are along the radial direction.

\subsection{Radial Electric Fields}

We focus on the case of radial electric fields, wherein we set $H(r)=c=0$ leaving our 3-potential of the form
\begin{equation}
    \mathrm{A}=- \phi(r) \mathrm{d} t.
\end{equation}
With our metric convention, the second of the generalized Maxwell equations \eqref{eq:gen_max} reads
\begin{equation} \label{eq:radmax}
\partial_\mu\left(r \sqrt{\frac{f}{g}} L_{\mcs} F^{\mu \nu}\right)=0.
\end{equation}
The only nonzero component of $F^{\mu \nu}$ will be $F^{tr}$ for our radial field, and reads as
\begin{equation}
    F^{tr}=-F^{rt}=-\frac{g \phi^{\prime}}{f}
\end{equation}
where prime denotes derivative with respect to $r$. Therefore \eqref{eq:radmax} becomes
\begin{equation}
\partial_r\left(\frac{r \sqrt{g} L_{\mcs} \phi^{\prime}}{\sqrt{f}}\right)=0
\end{equation}
which readily integrates to give
\begin{equation}
    \frac{r \sqrt{g} L_{\mcs} \phi^{\prime}}{\sqrt{f}}=q
\end{equation}
where $q$ is a constant of integration which relates to the black hole charge; we make this relation precise below. We cannot explore this expression further until we know the functional form of $f(r),g(r)$ and specify our NLED through $L(\mcs)$. Thus, we investigate the gravitational field equations.

Looking at \eqref{eq:FieldEq} and using our stress-energy tensor \eqref{SE-tensor} we have three nonzero diagonal components to consider. The first two are given by
\begin{align}
& -\frac{f\left(2 \Lambda r+g^{\prime}\right)}{2 r}=8 \pi\left(L_{\mcs} \phi^{\prime^2} g+L f\right) \label{eqtt} \\
& \frac{2 \Lambda f r+g f^{\prime}}{2 g f r}=-\frac{8 \pi\left(L_{\mcs}{\phi^{\prime}}^2 g+L f\right)}{f g} \label{eqrr},
\end{align}
and if we multiply \eqref{eqtt} by $-1/f$ and \eqref{eqrr} by $g$ we obtain
    \begin{align}
        & \frac{2 \Lambda r+g^{\prime}}{2 r}=-\frac{8 \pi \left( L_{\mcs} \phi^{\prime 2} g+L(\mcs) f\right)}{f} \\
        & \frac{2 \Lambda f r+g f^{\prime}}{2 f r}=-\frac{8 \pi \left( L_{\mcs} \phi^{\prime 2} g+L(\mcs) f\right)}{f},
    \end{align}
where we observe the right-hand side is the same in both cases. Therefore, if we subtract the two equations in any order, we obtain
\begin{equation}
    g^{\prime} f-g f^{\prime}=0
\end{equation}
which requires that $f = N g$ with $N$ being a constant. This constant can be set to unity without loss of generality since we can absorb it by rescaling $t$. Therefore, we have $f=g$ and our line element becomes
\begin{equation}
    ds^2 = -f(r) d t^2+\frac{d r^2}{f(r)}+r^2 d \varphi^2
\end{equation}
and our $tt,rr$ components of the field equations become identical and now read
\begin{equation} \label{eq:ein-22}
    \Lambda r+\frac{f^{\prime}}{2}=-8 \pi \left(L_{\mcs} \phi^{\prime 2}+L(\mcs)\right) r.
\end{equation}
With $f=g$, the generalized Maxwell equation reduces to
\begin{equation} \label{eq:gauss}
    r L_{\mcs} \phi^\prime = q.
\end{equation}
The final equation to consider is the $\varphi \varphi$ component of the field equations, which reads as
\begin{equation} \label{eq:ein-33}
    \Lambda+\frac{f^{\prime \prime}}{2}=-8 \pi  L(\mcs).
\end{equation}
Now, the equations \eqref{eq:ein-22} and \eqref{eq:ein-33} are not independent: \eqref{eq:ein-33} follows from \eqref{eq:ein-22} together with \eqref{eq:gauss}. Beginning with \eqref{eq:ein-22}, we can remove the appearance of $L_{\mcs}$ through \eqref{eq:gauss} by writing:
\begin{equation}
    L_{\mcs}=\frac{q}{r \phi^{\prime}}
\end{equation}
giving
\begin{equation}
    \Lambda r+\frac{f^{\prime}}{2}=-8 \pi  q \phi^{\prime}-8 \pi  r L(\mcs).
\end{equation}
Differentiating with respect to $r$ will yield
\begin{equation} \label{eq:field_der}
\begin{aligned}
    \Lambda+\frac{f^{\prime \prime}}{2}=& -8 \pi  q \phi^{\prime \prime}-8 \pi  L(\mcs) \\
    & -8 \pi  r L_{\mcs} \mcs^{\prime}.
    \end{aligned}
\end{equation}
By using $\mcs=\frac{1}{4}F_{\mu \nu} F^{\mu \nu}$ and our field strength tensor we have
\begin{equation}
    \mcs = -\frac{\phi^{\prime 2}}{2} \Rightarrow \mcs^{\prime}=-\phi^{\prime} \phi^{\prime \prime}
\end{equation}
putting the field equation \eqref{eq:field_der} into the form
\begin{equation} \label{eq:field_S'}
    \Lambda+\frac{f^{\prime \prime}}{2}=-8 \pi  q \phi^{\prime \prime}-8 \pi  L(\mcs)+8 \pi  r L_{\mcs} \phi^{\prime} \phi^{\prime \prime}.
\end{equation}
Making use of \eqref{eq:gauss} again in the last term in \eqref{eq:field_S'} gives
\begin{equation}
     \Lambda+\frac{f^{\prime \prime}}{2}=-8 \pi  q \phi^{\prime \prime}-8 \pi  L(\mcs)+8 \pi  q \phi^{\prime \prime}
\end{equation}
where the first and last terms on the right-hand side cancel, leaving us with
\begin{equation}
    \Lambda+\frac{f^{\prime \prime}}{2}=-8 \pi  L(\mcs)
\end{equation}
which is \eqref{eq:ein-33}.

We now relate the integration constant $q$ to the spacetime charge, which we denote $Q$.  We define the total charge in our spacetime through
\begin{equation}
    Q = \oint_{\partial \Sigma} L_\mcs \star F
\end{equation}
which represents an integral over a closed curve of constant $t$ and $r$~\cite{Poisson2004RelativistsToolkit}, and is a generalization of Gauss's flux integral to incorporate the NLED effects. Considering only radial fields, this equation will turn into
\begin{equation}
    Q = \int_0^{2\pi} d \varphi \sqrt{-g} L_{\mcs} F^{tr}.
\end{equation}
Using $F^{tr} = - \phi^\prime$, $\sqrt{-g}=r$, and \eqref{eq:gauss} this gives
\begin{equation}
    Q = - 2 \pi q
\end{equation}
which demonstrates that a positive $Q$ requires $q<0$ and vice versa. Thus, a positive electric field corresponds to $Q>0$ under the assumption that $L_\mcs>0$. From here on we work with the physical charge $Q$. Since $Q$ and $q$ differ only by a constant factor, derivatives taken at fixed $Q$ and at fixed $q$ coincide. In terms of $Q$, Gauss's law \eqref{eq:gauss} reads
\begin{equation} \label{eq:gauss_Q}
    r L_{\mcs} \phi^\prime = -\frac{Q}{2\pi}.
\end{equation}
We now demonstrate these methods with Maxwell electrodynamics. 

\subsubsection{Maxwell Electrodynamics}
We now look at the simplest theory, which is Maxwell electrodynamics under our conventions. For this case, we have the following Lagrangian
\begin{equation}
     L(\mcs)=\mcs \Rightarrow L(\mcs) = -\frac{\phi^{\prime 2}}{2}, \quad L_{\mcs}=1.
\end{equation}
Gauss's law \eqref{eq:gauss_Q} and the solution for $\phi$ are given by
\begin{equation}
    \phi^{\prime}=-\frac{Q}{2\pi r} \Rightarrow \phi=-\frac{Q}{2\pi} \ln \left(\frac{r}{r_0} \right) 
\end{equation} 
where $r_0$ serves as a constant of integration that creates a dimensionless argument inside the logarithm. For the metric function $f(r)$, the differential equation for Maxwell electrodynamics is given by
\begin{equation}
    \Lambda r+\frac{f^{\prime}}{2}=-\frac{Q^2}{\pi r}
\end{equation}
with solution reading
\begin{equation}
    f=-r^2 \Lambda-\frac{2Q^2}{\pi} \ln (r)+c_1 .
\end{equation}
With the constant of integration $c_1$, we decompose as $c_1 = \frac{2Q^2}{\pi}\ln r_1-m$ leaving us with
\begin{equation}
\begin{aligned}
 f& =-r^2 \Lambda-\frac{2Q^2}{\pi} \ln (r) + \frac{2Q^2}{\pi}\ln r_1-m \\
 f& = -r^2 \Lambda-\frac{2Q^2}{\pi} \ln \left(\frac{r}{r_1}\right) -m.
 \end{aligned}
\end{equation}
This decomposition was used to introduce a mass parameter $m$ while also creating a dimensionless argument inside the logarithm just like the solution for $\phi$. The importance here is that the mass scale $m$ is not an independent scale -- like it is in the 3+1-dimensional case -- but instead tied directly to the charge $Q$\footnote{This is why some authors prefer to omit the mass parameter in their solution~\cite{Clement:1995zt}.}. We, however, treat both $m$ and $r_1$ independently for thermodynamic considerations, following~\cite{Frassino:2015oca}. 
More commonly, rewriting the cosmological constant with the AdS length $\ell$ via $\Lambda = -1/\ell^2$ we have
\begin{equation}
    f=\frac{r^2}{\ell^2}-\frac{2Q^2}{\pi} \ln \left(\frac{r}{r_1}\right)-m.
\end{equation}
Lastly, the radial electric field, $E_r \equiv F_{rt}$, is
\begin{equation}
    E_r = \frac{Q}{2 \pi r}
\end{equation}
confirming that $Q>0$ gives an outward-pointing field.

\subsubsection{General Solution}
Following the Maxwell case, we consider that for any radial electric field solution governed by an NLED theory, the metric function will contain the mass and AdS portion: $\frac{r^2}{\ell^2}-m$ along with an NLED contribution. For the NLED portion, we need to consider what parameters it may contain. This consideration is important for the next section, which concerns the thermodynamics of these solutions. We denote the NLED portion of the metric function as $C$, and we assume it is a three-parameter function that does not depend on $\ell$; as such, we write the total metric function $f$ as
\begin{equation} \label{eq:met_nled}
    f = \frac{r^2}{\ell^2} -m  - C(r;Q,\beta,r_1).
\end{equation}
In $C(r;Q,\beta,r_1)$, our parameters are: $Q$ which represents the charge dependence, $\beta$ which represents a scale that enters at the level of the action, and $r_1$ as any possible length scale that arises from a constant of integration. Examples of theories containing such a $\beta$ are Born--Infeld electrodynamics
\begin{equation}
   L_{\rm BI}(\mcs)=\beta^2\left(\sqrt{1+\frac{2 \mcs}{ \beta^2}}-1\right), 
\end{equation}
which approaches Maxwell electrodynamics, $L(\mcs) = \mcs$, in the weak-field limit ($\beta \to \infty$),
or conformal electrodynamics~\cite{Conformal1,kubiznakconformal}
\begin{equation}
    L_{\rm conf}(\mcs)=-\frac{2}{3} \beta(-2 \mcs)^{3 / 4}.
\end{equation}

Inserting the metric function decomposition \eqref{eq:met_nled} into the field equations gives a differential equation for $C$:
\begin{equation}
    C'=16\pi r L(\mathcal{S}) - 8Q\phi'
\end{equation}
where prime denotes derivative with respect to the radial coordinate. Under this construction, $Q$ and $\beta$ will be present in the $L(\mcs)$ and $L_\mcs$ portions, and $r_1$ will arise from a constant of integration. However, we note that this additional scale may or may not be truly present. For the Maxwell case, it is present because we need a scale to create a dimensionless argument inside the logarithmic term.

We now examine the thermodynamics of these static radially charged black holes sourced by an arbitrary NLED theory, and show that they do not possess any critical behaviour.

\section{Thermodynamics}
\subsection{First Law \& Smarr Relation}
We consider the thermodynamics associated with a black hole that is given by the metric \eqref{eq:met_nled}, and follow the conventions outlined in~\cite{Frassino:2015oca}, working in extended phase-space thermodynamics. In this regime, the cosmological constant is promoted to a thermodynamic variable associated with pressure through
\begin{equation}
    P=-\frac{\Lambda}{8 \pi} = \frac{1}{8 \pi \ell^2 }
\end{equation}
which is positive for a negative cosmological constant. A positive cosmological constant would correspond to negative pressure (tension).

With our form of the metric function \eqref{eq:met_nled} we have the standard thermodynamic temperature and entropy defined by
\begin{equation}
T=\frac{f^{\prime}\left(r_{+}\right)}{4 \pi}, \quad S=\frac{\pi r_+}{2}
\end{equation}
where $r_+$ represents the outer horizon radius, the largest root of $f$. Using $f(r_+)=0$ we can define our thermodynamic mass $M$ as
\begin{equation}
    M = \frac{1}{8}\big(r_+^2/\ell^2-C(r_+)\big).
\end{equation}
Our thermodynamic potential conjugate to charge is given by
\begin{equation}
    \Phi =\frac{\partial M}{\partial Q}  
\end{equation}
where we hold all other parameters fixed, which gives us
\begin{equation}
 \Phi =-\frac{1}{8}\frac{\partial}{\partial Q} C\left(r_+;Q,\beta,r_1\right)
\end{equation}
and our thermodynamic volume is given by
\begin{equation}
\begin{aligned}
    V & = \frac{\partial M}{\partial \ell} \left( \frac{\partial P}{\partial \ell} \right)^{-1}, \\
    V & = \pi r_+^2.
\end{aligned}
\end{equation}
Assuming our parameters $\beta$ and $r_1$ are held fixed, our thermodynamic variables adhere to the first law of black hole thermodynamics given by
\begin{equation}
    d M= TdS + V dP + \Phi d Q.
\end{equation}

For black holes with zero charge, the Smarr~\cite{Smarr} relation reads~\cite{Kastor:2010gq}
\begin{equation}
    0 = TS - 2PV.
\end{equation}
For black holes which possess nonzero charge, the contribution from $C(r; Q, \beta, r_1) $ will enter into the Smarr relation, but no universal Smarr formula can be written without specifying $C$. For the Maxwell case, we have
\begin{equation}
    C(r;Q,\beta,r_1) = \frac{2 Q^2}{\pi} \ln \left(\frac{r}{r_1}\right)
\end{equation}
and the Smarr relation is
\begin{equation}
    0 = TS - 2PV +\frac{Q^2}{4 \pi}
\end{equation}
which may be written as
\begin{equation}
    0 = TS - 2 PV + r_1 \frac{\partial M}{\partial r_1}.
\end{equation}
Thus, at this level, we do not impose any generalized Smarr formula, and only note that it can be constructed once a specific theory is known.

\subsection{Critical Points}

We now examine the possible critical points associated with a black hole with metric function given by \eqref{eq:met_nled}. To determine the critical points, we look for inflection points of the equation of state. Thus, if we can find the equation of state $P(r_+;T, Q, \beta, r_1)$ the inflection points, at fixed $T$, $Q$, $\beta$ and $r_1$, will solve
\begin{equation} \label{eq:infelction}
    \frac{\partial P}{\partial r_+}=0, \quad \frac{\partial^2 P}{\partial r_+^2}=0.
\end{equation}
This inflection point will yield the critical pressure, temperature, and radius respectively $(P_c, T_c, r_c)$. To find our equation of state, we invert our temperature function and solve for $P$.

Beginning with
\begin{equation}
    T=\frac{r_+}{2 \pi \ell^2}-\frac{1}{4\pi} C'(r_+;Q,\beta,r_1)
\end{equation}
where prime denotes derivative with respect to $r_+$,
we can express $T$ in terms of the pressure instead of the AdS length using
\begin{equation}
    P=\frac{1}{8 \pi \ell^2} \Rightarrow \ell^2=\frac{1}{8 P \pi}
\end{equation}
to give
\begin{equation}
    T=4 r_{+} P-\frac{1}{4\pi}  C'(r_+;Q,\beta,r_1).
\end{equation}
Inverting this expression for $P$, we obtain our equation of state for a charged black hole for an arbitrary NLED theory with a radial electric field
\begin{equation}
    P=\frac{T}{4 r_+}+\frac{C'(r_+;Q,\beta,r_1)}{16 r_+ \pi}.
\end{equation}
Given the critical temperature and radius, the critical pressure follows from the equation of state:
\begin{equation}
    P_c =\frac{T_c}{4 r_c}+\frac{C'(r_c;Q,\beta,r_1)}{16 r_c \pi}.
\end{equation}
The critical temperature and radius are found from the inflection point equations \eqref{eq:infelction} above. From the first equation we have
\begin{equation} \label{eq:inf_T}
    0=-\frac{T}{4 {r_+}^2}-\frac{C'(r_+;Q,\beta,r_1)}{16 {r_+}^2 \pi}+\frac{C''(r_+;Q,\beta,r_1)}{16 r_+ \pi}
\end{equation}
which gives the critical temperature
\begin{equation} \label{eq:crit_temp}
    T_c=-\frac{C'(r_c;Q,\beta,r_1)}{4 \pi}+\frac{r_c C''(r_c;Q,\beta,r_1)}{4 \pi}
\end{equation}
when evaluated at the critical radius.
The second inflection equation reads
\begin{equation} \label{eq:inf_2}
    \begin{aligned}
        0=&\frac{T}{2 {r_+}^3}+\frac{C'(r_+;Q,\beta,r_1)}{8 {r_+}^3 \pi}-\frac{C''(r_+;Q,\beta,r_1)}{8 {r_+}^2 \pi}\\
        & +\frac{C'''(r_+;Q,\beta,r_1)}{16 r_+ \pi}.
    \end{aligned}
\end{equation}
Evaluating at the critical radius and temperature, we insert our critical temperature expression \eqref{eq:crit_temp} into \eqref{eq:inf_2} and after some algebra we obtain
\begin{equation}
    0=\frac{C'''(r_c;Q,\beta,r_1)}{16 r_c \pi}.
\end{equation}
Therefore, the critical radius is the root(s) of
\begin{equation} \label{eq:crit_root}
    C^{\prime \prime \prime}\left(r ; Q, \beta, r_1\right)=0.
\end{equation}

We now wish to prove that no roots exist for this equation. To prove this statement, we return to our field equation for $C$ and analyse it further. With our metric \eqref{eq:met_nled}, the differential equation on $C$ reads
\begin{equation} \label{eq:c_diff}
    C^{\prime}(r;Q,\beta,r_1)=16 \pi L(\mcs) r - 8Q\phi^{\prime}.
\end{equation}
Taking the derivative with respect to $r$ in \eqref{eq:c_diff}, we obtain
\begin{equation} \label{eq:c_diff2}
    C^{\prime \prime}(r;Q,\beta,r_1)=16 \pi\left(L_{\mcs} \mcs^{\prime} r+L(\mcs)\right)-8Q\phi^{\prime \prime}.
\end{equation}
Using
\begin{equation}
    \mcs^\prime = -\phi^{\prime} \phi^{\prime \prime}
\end{equation}
from Sec. III\,A, \eqref{eq:c_diff2} becomes
\begin{equation} \label{eq:c_diff22}
    C^{\prime \prime}(r;Q,\beta,r_1)=16 \pi\left(-L_{\mcs} \phi^{\prime} \phi^{\prime \prime} r+L(\mcs)\right)-8Q\phi^{\prime \prime}.
\end{equation}
Making use of Gauss's law \eqref{eq:gauss_Q} to remove $L_\mcs$ in \eqref{eq:c_diff22} we obtain
\begin{equation}
    C^{\prime \prime}(r;Q,\beta,r_1)=16 \pi L(\mcs).
\end{equation}
Taking another derivative with respect to $r$ we obtain
\begin{equation}
    C^{\prime \prime \prime}(r;Q,\beta,r_1)=16 \pi L_{\mcs} \mcs^{\prime}
\end{equation}
and using $\mcs^\prime$ and Gauss's law again we obtain
\begin{equation} \label{eq:C_EOM}
    C^{\prime \prime \prime}(r;Q,\beta,r_1)=\frac{8 Q \phi^{\prime \prime}}{r}.
\end{equation}

The equation given by \eqref{eq:C_EOM} is the equation which our NLED function $C(r; Q, \beta, r_1)$ must adhere to from the field equations. The expression \eqref{eq:crit_root} is the ``constraint'' which the critical point must satisfy. Combining \eqref{eq:crit_root} and \eqref{eq:C_EOM}, a critical point requires $\phi^{\prime\prime}(r_c)=0$ for $Q\ne0$. We show that if $\phi^{\prime \prime}=0$, then the generalized Gauss's law would not be satisfied, thus we cannot have any critical points.

Looking at the generalized Maxwell equations
\begin{equation}
    \nabla_\mu\left(L_{\mathcal{S}} F^{\mu \nu}\right)=0
\end{equation}
there is only one nonzero component, which comes from $\nu=t$, and gives the following differential equation on $\phi$
\begin{equation}
    \frac{\phi^{\prime \prime} L_{\mcs} r+\phi^{\prime}\left(r L_{\mcs}^{\prime}+L_{\mcs}\right)}{r}=0.
\end{equation}
With $L_{\mathcal{S}}=\partial L(\mathcal{S}) / \partial \mathcal{S} $ we write $L_{\mcs}^{\prime} = L_{\mcs \mcs} \mcs^\prime$, and using $\mathcal{S}^{\prime}=-\phi^{\prime} \phi^{\prime \prime}$ our differential equation can now be written as
\begin{equation}
    \frac{\phi^{\prime \prime} L_\mcs r+\phi^{\prime}\left(-r L_{\mcs \mcs } \phi^{\prime} \phi^{\prime \prime}+L_\mcs\right)}{r}=0.
\end{equation}
Evaluating this at the critical radius $r_c$, where $\phi^{\prime \prime}(r_c)=0$ and assuming no divergences in any other term, leaves
\begin{equation}
    \frac{\phi^{\prime}(r_c) L_{\mcs}}{r_c}=0.
\end{equation}
This result, however, contradicts our general solution to the Maxwell equation
\begin{equation}
     L_{\mathcal{S}} \phi^{\prime}=-\frac{Q}{2\pi r}
\end{equation}
assuming that $Q \ne 0$. 
Therefore, we can conclude that no critical radius exists, and as such, no critical points will exist. Critical points are necessary for the introduction of oscillatory behaviour in the $P$--$r_+$ diagram, and a swallowtail structure in the $G$--$T$ plane, characteristic of a van der Waals-style gas. Thus, the absence of critical points rules out all phase transitions in the canonical (fixed-$Q$) ensemble.  

\section{Conclusion}

In this paper we provide an in-depth analysis of the thermodynamics of a radially charged black hole sourced by nonlinear electrodynamics. We have demonstrated that under the point-like prescription for charge distribution, there can be no critical behaviour for these black holes. These results contradict the claims of Ref.~\cite{Wang_2020}, which reports criticality that mimics van der Waals fluids. The foundation of our proof lies in the ability to invert thermodynamic temperature to obtain the thermodynamic equation of state. To do this in complete generality for an arbitrary NLED theory, we thus imposed that the arbitrary NLED in question did not depend on the AdS length $\ell$. This is of course a choice we have made such that we \textit{could} invert to obtain an equation of state, as well as having a familiar thermodynamic volume that coincides with the area enclosed by the horizon.

Previous studies that have claimed a critical point associated with NLED~\cite{Wang_2020} are thus incorrect. These studies assume that the metric has a \textit{specific} form that will yield the results they are looking for. They then write the field equations and generalized Maxwell equation as functions of $r$ only, and state what the Lagrangian, as a function of $r$, must be given this metric. As the authors themselves note (Sec. II of Ref.~\cite{Wang_2020}), this Lagrangian cannot be written as a function of the invariant $\mcs$ alone. Therefore, the claimed critical points do not correspond to any NLED theory of the form $L(\mcs)$, to which our general proof applies.

Areas of study we wish to consider for future work include a magnetically charged black hole, and a black hole with a non-radial electric field. A second, more consequential, area of future study would take into consideration rotating black holes~\cite{Martinez:1999qi}. The effects of rotation may allow for critical points to be present, but this proposition would require a more detailed study. If no critical behaviour is seen in the rotating case, this would be in contrast to what is seen for charged and rotating black holes in 3+1 dimensions~\cite{Kubiznak:2012wp,Gunasekaran:2012dq}.

\section*{Acknowledgements}

I would like to thank David Kubiz\v n\'ak for useful discussions during this project, and Robert B. Mann for useful discussions and comments on an early version of this manuscript. The research at the University of Lethbridge is supported by Quantum Horizons Alberta and by the Natural Sciences and Engineering Research Council of Canada through Discovery Grant RGPIN-2026-05926.

%\clearpage
\bibliographystyle{jhep}   
\bibliography{citations}

\end{document}